\documentclass{article} 
\usepackage{iclr2027_conference,times}
\setcitestyle{numbers,square,comma,sort&compress}

\usepackage{hyperref}
\usepackage{url}
\usepackage{graphicx}
\usepackage{booktabs}
\usepackage{multirow}
\usepackage{ragged2e}
\usepackage{amsfonts}

\title{Deployment-Oriented Uncertainty Quantification Should be Designed Around the Human--AI--UQ Interaction and its Downstream Consequences}

\author{Ciaran Bench\thanks{This version of the preprint represents my own views and not my employer's.}}
\iclrfinalcopy
\begin{document}

\maketitle
\lhead{}
\pagestyle{plain}
\begin{abstract}
In this brief note, we highlight two often overlooked methodological weaknesses (among several) that limit the practical utility of commonly used uncertainty quantification (UQ) techniques in machine learning. One is that, while UQ aims to provide some indication of the trustworthiness of a model's predictions, popular methods are not typically developed in a manner that considers the consequences of using uncertainties in a decision-making process. The other is that UQ methods make use of statistically correlated feature associations in training data, where careful consideration of the generalisability/stability of all relevant associations is not always considered in UQ evaluation practice. In many deployment contexts, error in uncertainty matters to the extent that it changes downstream outcomes; from this reference point, we distinguish between miscalibration/poor  reliability that is decision-irrelevant in a particular workflow and that which amplifies decision costs. We emphasise that uncertainty is interpreted and acted upon in a decision-making process to choose an action whose consequences may be asymmetric with respect to other possible prediction-action pairs. We advise that strategies for performing UQ should therefore start from a formal account of the full human-AI-UQ decision process, and work backwards to determine adequate design choices for minimising decision-relevant miscalibration/poor reliability. It should also involve the more careful characterisation of feature associations that underpin uncertainty estimation to provide a means to better characterise the ability for methods to generalise to previously unseen examples.
\end{abstract}

\section{Introduction}
The risk of poor performance on previously unseen data has slowed the deployment and adoption of machine learning models in more practical settings (e.g. clinical application). Uncertainty quantification (UQ) in machine learning aims to provide some indication of the reliability of a model's predictions, which may facilitate its trustworthy use in practice. However, there are several core methodological weaknesses with common frameworks that limit their practical utility. Here, we highlight two often overlooked aspects in design methodology and evaluation practice: the lack of consideration of the consequences of using uncertainties to inform actions, and the characterisation of the feature associations that underpin uncertainty estimation.

\subsection{UQ and decision consequences}

The conventional workflow for uncertainty quantification in machine learning is to make design choices that maximise some notion of reliability (e.g. calibration, or coverage) \cite{he2026survey,abdar2021review}. This is typically viewed through simple conceptual frameworks, where focus is placed on capturing some notion of the reliability in the estimate of the measurand (quantity of interest predicted by the model). However, this doesn't provide an indication of the consequences that may occur when using predictions in a decision making process \cite{smith2024rethinking}. 

More formally, common UQ frameworks tend to pose uncertainty estimation as providing an \textit{ex ante} expression of \textit{prediction error}. Here, a model's estimate of the measurand (quantity of interest) is accompanied by some indication of the doubt in the prediction. 
I.e., given an input $x$, a model $f$ (with parameters $\theta$) produces a prediction of the measurand,
\begin{equation} 
\widehat{y} = f_{\theta}(x).
\end{equation} 
UQ methods enable the estimation of a corresponding uncertainty representation $U$ which may be produced using methods derived or inspired by frequentist or Bayesian methods or other heuristic approaches \cite{he2026survey,abdar2021review}. These may be part of the model's optimisation procedure, or applied post-hoc on model predictions. $U$ may be expressed as a scalar uncertainty score, a predictive variance, a prediction interval, or a prediction set among other expressions. 

Some UQ methods aim to ensure that $U$ contains information about a predictive loss, \begin{equation}
L_{\mathrm{pred}} = \ell\!\left(f_{\theta}(X),Y\right).
\end{equation}
More strongly, $U$ may be intended to estimate a conditional property of the prediction error, such as the conditional expected predictive loss: \begin{equation} 
U(x) \approx \mathbb{E}\!\left[ \ell\!\left(f_{\theta}(x),Y\right) \,\middle|\, X=x \right],
\end{equation}
or aim to satisfy a coverage guarantee, or estimate some aspect of the conditional distribution.
Methods for evaluating the quality of uncertainties consider several factors including coverage, calibration, and sharpness evaluated globally (over the whole test set), or over local subsets of the test data \cite{gneiting2007probabilistic,gneiting2007strictly}. Some methods may provide uncertainties with certain statistical guarantees, e.g. conformal prediction has coverage guarantees under certain assumptions about the test data \cite{angelopoulos2023conformal}.

However, this may not be the most relevant information to provide in a given deployment scenario, where some indication of \textit{the consequences of using predictions} in a given decision making processing may be desired instead. Emerging decision-theoretic frameworks provide a means to express uncertainty as expected decision cost, which caters to this view \cite{smith2024rethinking}.

Here, $Y$ denotes the target random variable/quantity of interest where $a \in \mathcal{A}$ are the actions made based on a model's prediction according to a decision policy. The cost associated with a given $a$ is described by a loss function
\begin{equation}
L(a,Y).
\end{equation}
Yet $y$ is unknown, so the \textit{expected} loss is computed,
\begin{equation} 
C(a \mid x) = \mathbb{E}\!\left[ L(a,Y) \,\middle|\, X=x \right],
\end{equation}
where $x$ denotes the information available when the decision is made. Here, a cost may be discretised by considering the cost for a discrete set of possible target states $y$ associated with taking an action.
\begin{equation}
C(a \mid x) = \sum_{y} L(a,y) P(Y=y \mid X=x).
\end{equation}
Here, the cost terms encode the cost of taking an action given the target variable. This is a simplified decision-theoretic formulation in which loss is specified directly as a function of action and target. In deployment settings, costs may arise through downstream outcomes and the human–AI decision process, as represented by $O_t$ below.

In many deployment scenarios, model outputs are used to inform the choice of a given action. Let $A \in \mathcal{A}$ denote the action taken based on a model's prediction. Let $M=f_{\theta}(X)$ denote the model output, $U$ an accompanying uncertainty representation, $E$ the deployment environment or context, and $H$ the characteristics and state of the decision-maker. The decision-making process may then be represented by \begin{equation} 
A^{\pi} \sim \pi(a \mid M,U,E,H), 
\end{equation} 
where $\pi$ denotes the decision policy used by the decision-maker. Let $D$ denote the \textit{fidelity} with which the selected action is implemented (representing whether and how consistently the decision-maker follows the action $A^{\pi}$ prescribed by the formal decision policy, including possible deviation from or override of that action), and let $O_t \in \mathcal{O}$ denote the downstream outcome observed based on the prediction/action and ground truth state after some elapsed time $t$ (here we do not consider staggered outcomes for simplicity, but this may be relevant in deployment contexts). The distribution of the realised decision outcome may be represented as
\begin{equation} 
O_t \sim P(O_t \mid A,Y,E,H,D,Z),
\end{equation} 
where $Y$ is the underlying prediction target and other unspecified contextual/environmental factors may be represented by a latent variable $Z$ and the actual implemented action is $A \sim P(A\mid A^{\pi}, D, E, H)$. The cost of an outcome (e.g. false positive for discrete binary classification as one possible form) is given by $L_{\mathrm{out}}(O_t)$.



Some actions may incur greater costs than others if they are chosen or implemented incorrectly. The way in which uncertainty is miscalibrated or unreliable will influence how accurately actions are chosen, and consequently, downstream decision costs. Therefore, in deployment-oriented scenarios, design choices for UQ should aim to account for this asymmetry in decision consequences, and minimise decision-relevant cost as opposed to more generic notions of reliability that  consider simpler properties of the estimated measurand without reference to the decision-making process. 

Consider a hypothetical fraud-detection model (binary classifier) whose confidence is used to decide whether transactions are approved or blocked. In a deployment environment, it's found that users inconsistently follow the policy-recommended action or frequently override predictions for low confidence examples \cite{fregosi2026too}. Improving low-confidence calibration may therefore have little effect on realised actions or costs if behaviour persists. For higher-confidence predictions, suppose users follow model recommendations more consistently, so miscalibration more directly changes which transactions are blocked or approved. Assuming behaviours on low-confidence estimates remain persistent, calibration should be prioritised in this higher-confidence region, where improved statistical reliability is more likely to produce better decisions and reduce downstream cost. Alternatively, one could perhaps re-express confidence in some other way, such that decision policy will be followed more consistently. Thus, the value of calibration depends not only on the magnitude of miscalibration, but also on how uncertainty influences action selection and how faithfully selected actions are subsequently implemented.

More formally, let \(Y\in\{0,1\}\) denote whether a transaction is legitimate or fraudulent, \(M\) the model prediction, and \(U\) its confidence. The decision policy recommends an action \(A^{\pi}\in\{\mathrm{approve},\mathrm{block}\}\) according to \(A^{\pi}\sim\pi(a\mid M,U,E,H)\). Separately, \(D\) represents fidelity to the policy-prescribed action and may encode whether the decision-maker follows or overrides it, which may vary with confidence, such that \(D\sim P(D\mid A^{\pi},U,E,H)\). The resulting outcome from the implemented action \(A \sim P(A\mid A^{\pi}, D, E, H)\) follows \(O_t\sim P(O_t\mid A,Y,E,H,D,Z)\), with cost \(L_{\mathrm{out}}(O_t)\). Confidence miscalibration is most consequential where it changes the selected action and that action is implemented with high fidelity.

\textit{This suggests a revised UQ workflow}: developers should first specify the decision, the available actions, the outcome costs, and how the user is expected or observed to respond to uncertainty. These elements help determine decision-relevant forms of miscalibration/poor reliability and where errors in uncertainty estimation are most consequential. This then can inform how the method should be parameterised or developed to minimise costs. 

The concepts presented here align with risk-control based methods in UQ, (e.g. conformal risk control \cite{angelopoulos2024conformalrisk}) and decision-theoretic uncertainty frameworks \cite{smith2024rethinking}. They also align with recent work formalising a decision-aligned UQ evaluation framework \cite{schneider2026decision}. In principle, these frameworks can incorporate human interaction by defining risk over the actions and outcomes emerging from a decision-making process. But the human--AI--UQ interaction may be left implicit within a prespecified policy or loss, rather than treated as an object that must itself be formalised, empirically characterised, and used to derive requirements for UQ design and evaluation within these frameworks.  We argue that because cognitive biases in interacting with AI systems and other contextual/environmental factors influence the translation from predictive uncertainty to final action, and may feature richer behavioural policies than those encoded by a prespecified utility family or idealised decision rule \cite{schneider2026decision}, a full empirical characterisation of the human-AI-UQ interaction pipeline is needed to derive a consequential, decision-aligned utility metric.


This perspective also complements recent work treating uncertainty as a strategic signal in human--AI decision-making ~\cite{doulaposition}, constructing collaborative human--AI prediction sets~\cite{noorani2025human}, and calibrating uncertainty estimates to minimise the costs induced by a specified decision-maker~\cite{canal2024decision}. Our emphasis is on the broader deployment process: the human interpretation, decision fidelity, environment, and downstream outcome mechanism should themselves be characterised and used to derive requirements for UQ design and evaluation.

\subsection{Feature associations in UQ}

Popular uncertainty quantification methods are generally associational rather than causal. Deep ensembles, Bayesian neural networks, Monte Carlo dropout, Gaussian processes, evidential methods and related approaches quantify uncertainty in a predictive relationship learned from observed data, while calibration and conformal methods adjust or provide guarantees for predictions under assumptions about the relationship between calibration and deployment data \cite{he2026survey,abdar2021review}. In their standard predictive use, none of these methods identify the causal mechanisms generating the outcome or determine how predictions would change under interventions, shifts in environment or changes to those mechanisms. 

I.e., learned uncertainty estimates can reflect features that causally indicate predictive variability along with generic associations that \textit{happen} to correlate with error in the training data. For example, the Gaussian negative log-likelihood may encourage a model to assign greater variance to inputs associated with larger residuals; the objective does not determine why a feature predicts those residuals or whether the relationship will persist after deployment \cite{bench2026uncertaintylearnedcorrelationtrainingspecific}. Uncertainty estimates here reflect the reliability in the predicted measurand as long as these are represented in the unseen data in the same way as the learned mapping. Effective strategies for addressing these limitations require the careful characterisation of these feature associations. \cite{bench2026uncertaintylearnedcorrelationtrainingspecific} provides an example of how uncertainty magnitude can change with and without the presence of key feature associations for a model trained with a GNLL loss. 

While there are several works that note the negative consequences and consider accounting for distribution/data domain shift in UQ \cite{ovadia2019trust,li2022uncertainty} (in particular for methods like conformal prediction, which have exchangeability requirements \cite{tibshirani2019conformal}), such methods do not generally identify or characterise why particular features are associated with prediction error and so do not account for all factors that may influence the reliability of uncertainty estimation in deployment scenarios. Our concern is not that data domain shift has itself been overlooked, but that the broader associational basis and causal or environmental stability of uncertainty estimates produced by mainstream UQ methods remain comparatively underexamined, yet still may have significant influence over the utility of methods in practical settings.

\section{How considering decision-utility can influence design choices in UQ}

Evaluation practice in uncertainty quantification should aim to capture the extent to which the use of uncertainty consistently lowers negative decision consequences under: typical variations in the properties of test data (e.g. data domain shift), deployment environment, and decision process; this may help guide design choices that help improve the utility of a UQ method. E.g. consider the well-known and common scenario where it is known \textit{a priori} that certain data subgroups incur higher decision costs if wrong actions are chosen; consequently, UQ methods that aim for marginal coverage (e.g. generic conformal prediction) are less appealing. This has spurred the development of UQ methods that aim to accommodate these challenges, motivating group-conditional validity \cite{vovk2005algorithmic}. However, UQ methods need to be designed to cater to aspects of the decision process that are not typically factored into commonly used frameworks.Placing emphasis on the decision-making process in evaluation practice may help guide the formulation of more practically useful UQ methods.

\section{Improving evaluation practice in UQ}
Evaluation practice in UQ should also be revised to account for the human-AI-UQ interaction.  

\subsection{The Human-AI-UQ interaction needs formalisation}
Existing accounts do not yet provide a widely adopted, unified formalism for describing and characterising the way humans interact with uncertainty estimates from ML models to make decisions. This limits the precision with which one can think about suitable design choices for maximising the decision-utility of estimated uncertainty. A formal characterisation of this interaction may help improve the ways UQ methods or evaluation practice can cater to the most consequential aspects of decision workflows. E.g. for an ML-based image segmentation task, where a UQ method provides a 2D spatial distribution of uncertainty estimates, how might one characterise the way these uncertainties are used to inform decisions made from the predicted segmentation? Existing works provide taxonomies of uncertainty representations and visual encodings \cite{potter2011quantification}, cognitive frameworks for decision-making with visualisations \cite{padilla2018decision}, and frameworks for evaluating how uncertainty visualisations affect human judgement \cite{hullman2018pursuit}. However, these do not provide a unified account connecting the model output, the expression and reliability of its uncertainty, its presentation to the user, the user's interpretation, the resulting action, and its downstream consequences.

For example, an image-segmentation system might provide pixel-wise uncertainty, boundary uncertainty, or a single confidence score for the complete segmentation, each supporting different actions such as local correction, acceptance, or deferral. However, ML-produced uncertainty may require a specialised interaction framework because it is learned from data and can be miscalibrated in structured, prediction-dependent ways. For example, it may systematically underestimate error for particular classes, subgroups, image regions, or unfamiliar acquisition conditions while appearing well calibrated overall in ways that are different than classic UQ methods. The framework should therefore describe how users interpret and act on uncertainty when its reliability varies across inputs, and how such conditional failures affect the selected action and downstream outcome.

These broader concepts align with arguments made in \cite{anyabolu2026visualizing}, that make one part of human–AI interaction under uncertainty explicit: their rule-based framework specifies how multiple uncertainty conditions are combined into an oversight cue. We call for a broader formalisation, such as an interaction ontology that represents what an uncertainty estimate means, how it is communicated, and how users interpret and act on it.

\subsection{Considering the decision workflow}
Evaluation should consider the full decision-making workflow from uncertainty estimation to downstream consequences; conventional metrics such as calibration error, coverage, sharpness, and selective prediction performance remain important, but they are insufficient to establish that uncertainty improves decisions in a particular deployment process. These properties should be assessed locally within relevant subgroups (i.e. where errors may have different consequences), rather than only as averages over the complete test population.

Additionally, evaluation should examine whether the uncertainty estimate retains its utility under changes in the data-generating environment that would be expected in real deployment scenarios. Controlled interventions, stress tests, subgroup analysis, and evaluation across environments can help determine whether uncertainty depends on information and feature associations consistently represented in the target environments, or otherwise.

The purpose of this broader evaluation is not to replace general statistical metrics with a single application-specific utility score. Rather, it is to connect statistical reliability, generalisability, human response, and outcome consequences. This would facilitate the process of formulating design choices that are appropriate for the intended deployment process. 

\section{Conclusion}
We have described how the lack of consideration of decision consequences, and feature associations in commonly implemented strategies for UQ in deep learning affect their practical utility in deployment environments. In this setting, uncertainty is part of a wider process in which a model output and an uncertainty are interpreted by a user and translated into an action, and ultimately connected to a downstream outcome. Evaluations of statistical reliability remain, but they do not by themselves establish that an uncertainty estimate will provide decision-utility, which is often what is of interest in deployment scenarios.

We call for two complementary changes in how deployment-oriented UQ is developed. First, UQ should be consequence-grounded; developers should specify the available actions, the human or automated decision policy, the costs of possible outcomes, and the conditions under which errors in estimated uncertainty change decisions. This makes it possible to distinguish uncertainty errors that are decision-irrelevant from those that amplify downstream cost. Second, the mapping from inputs to uncertainty should be more closely examined in relation to its environmental stability than what is reported in common practice. Beyond more generic notions of exchangeability and distribution shift, learned uncertainty may encode training-specific feature associations, and reliability observed within one data domain does not guarantee that these associations will remain informative after deployment.

This perspective does not remove the need for calibrated probabilities, valid coverage guarantees, or other conventional measures of uncertainty reliability. We encourage developers to justify why the information used to estimate uncertainty is expected to remain informative in the intended environment and to demonstrate that communicating this uncertainty improves the decisions for which it was designed. Formalising these requirements would provide a clearer basis for designing, comparing, and validating UQ methods for practical deployment.

\bibliographystyle{ieeetr}
\bibliography{bib}

\end{document}